\documentclass[conference]{IEEEtran}
\IEEEoverridecommandlockouts
\usepackage{cite}
\usepackage{amsmath,amssymb,amsfonts}
\usepackage{algorithmic}
\usepackage{graphicx}
\usepackage{textcomp}
\usepackage{xcolor}
\usepackage[numbers]{natbib}

\usepackage{tikz}
\usepackage{pgfplotstable}
\pgfplotsset{compat=newest}
\usepackage{placeins}

\usepackage{pgfplots}
\usepackage{pgfgantt}

\usepackage{multirow}
\usepackage{booktabs}
\usepackage{tabularx}
\usepackage{longtable}
\usepackage{array}
\newcolumntype{M}[1]{>{\centering\arraybackslash}m{#1}}
\newcolumntype{R}[1]{>{\raggedleft\arraybackslash}m{#1}}
\newcolumntype{L}[1]{>{\raggedright\arraybackslash}m{#1}}
\newcolumntype{Y}{>{\raggedright\arraybackslash}X}
\usepackage{hyphenat}
\usepackage{enumerate}
\usepackage[shortlabels]{enumitem}
\usepackage{enumitem}
\usepackage{hyperref}
\hypersetup{
    colorlinks=true,
    linkcolor=blue,
    citecolor=blue,
    urlcolor=blue
}

\newcommand\blfootnote[1]{%
  \begingroup
  \renewcommand\thefootnote{}\footnote{#1}%
  \addtocounter{footnote}{-1}%
  \endgroup
}

\def\BibTeX{{\rm B\kern-.05em{\sc i\kern-.025em b}\kern-.08em
    T\kern-.1667em\lower.7ex\hbox{E}\kern-.125emX}}
\begin{document}

\title{Perspectives of Teachers and Parents on Cyber Security Education for Children in England}
\author{
\IEEEauthorblockN{1\textsuperscript{st} Temesgen Kitaw Damenu\thanks{Co-corresponding authors: T. K. Damenu (td329@kent.ac.uk) and S. Li (s.j.li@kent.ac.uk).}}
\IEEEauthorblockA{\textit{School of Computing \& iCSS} \\
\textit{University of Kent}\\
Canterbury, UK \\
td329@kent.ac.uk}
\and
\IEEEauthorblockN{2\textsuperscript{nd} Alexandra Covaci}
\IEEEauthorblockA{\textit{School of Engineering, Mathematics and Physics \& iCSS} \\
\textit{University of Kent}\\
Canterbury, UK \\
a.covaci@kent.ac.uk}
\and
\IEEEauthorblockN{3\textsuperscript{rd} Shujun Li}
\IEEEauthorblockA{\textit{School of Computing \& iCSS} \\
\textit{University of Kent}\\
Canterbury, UK \\
s.j.li@kent.ac.uk}
}

\maketitle

\begin{abstract}
The importance of cyber security education for children is increasing due to the risks associated with their interaction with digital platforms and the need to introduce technical cyber security concepts early. As teachers and parents are at the forefront of this mission, their perspectives are important to identifying gaps and designing effective interventions. However, little has been reported about the perspectives of teachers and parents regarding the extent to which children apply their cyber security lessons in their everyday online interactions. Our work addresses this gap by conducting a codebook-based thematic analysis of data collected from 29 semi-structured interviews with 15 school teachers/staff and 16 parents, who shared their views on existing cyber security education for children aged 11--14 in England and what could be done to improve current practices. Teachers reported that most children are receptive to the education provided and aware of online safety practices in class but take unsafe actions in real online settings. This is common especially on social media and gaming platforms, which were highlighted as central risk environments. Parents reported a similar awareness-action gap and questioned the generic lessons provided to children. Teachers in some schools acknowledged parents' concerns regarding generic lessons, and reported that cyber security education is constrained by limited capability, short teaching periods, lack of resources, and insufficient collaboration among stakeholders. Participants saw potential benefits in game-based learning. We synthesise the findings into candidate requirements for designing scenario-based games that may help children to take situated actions in their daily online interactions.
\end{abstract}


\blfootnote{\textit{This work has been submitted to the IEEE for possible publication. Copyright may be transferred without notice, after which this version may no longer be accessible.}}

\section{Introduction}

Children's online presence and access to educational, entertainment, and social interaction platforms have increased, which in turn has created greater online safety risks for them.~\cite{kaya2026understanding}. In addition, there is a growing need to introduce technical cyber security concepts and increase children's interest in the field, so that they can better understand cyber security and consider it as a potential career~\cite{christensen2023privacy}. Therefore, providing effective cyber security education for children is becoming more important. Realising such education requires active participation from relevant stakeholders~\cite{saglam_systematic_2023}. The primary stakeholders in children's education include teachers and other school staff members, parents, curriculum developers, and policymakers. These stakeholders strongly influence children's cyber security education; therefore, their perspectives are important in shaping it~\cite {maqsood2021they, quayyum_collaboration_2023}.

Previous studies have identified teachers' and parents' perspectives on different aspects of cyber security education targeting children~\cite{maqsood2021they, mishna2020if, sharples2009safety}. However, their joint perspectives regarding the extent to which children aged 11--14 in England apply their cyber security lessons in their everyday online interactions are not sufficiently addressed. Existing studies focus on either teachers'~\cite{maqsood2021they} or parents'~\cite{quayyum_collaboration_2023} perspectives alone and do not represent the current situation, particularly in England~\cite{sharples2009safety}. In addition, the requirements of teachers and parents to design cyber security learning resources, especially educational games, for children are not sufficiently identified. Therefore, this paper addresses these gaps by conducting 29 semi-structured interviews with 31 participants: 16 parents and 15 school teachers and other staff members such as designated safeguarding leads who directly influence children's cyber security education and support (the term `teachers' hereafter includes these staff members too). It aims to identify strengths and gaps in current cyber security education for children aged 11--14 in England, as well as key requirements for designing effective cyber security educational games. To achieve these aims, the following research questions (RQs) were addressed.

\newlist{RQ}{enumerate}{1}
\setlist[RQ]{label=\textbf{RQ\arabic*:}, left=2\parindent}
\begin{RQ}
\item What cyber security challenges (risks and incidents) are children facing?
\item What key cyber security concepts and content are included in educational programs and extra-curricular activities targeting children, and how are these concepts being taught?
\item How do parents perceive the effectiveness of cyber security education that their children receive at school?
\item How can cyber security education be delivered using games and gamification to effectively engage and teach children?
\end{RQ}

Our findings show contact with online strangers, grooming, and cyber bullying are among the primary risks, and social media and gaming platforms are central risk environments for children. Schools provide cyber security education covering several concepts. Although current education raises awareness of different concepts, it falls short of enabling children to apply these lessons in their daily online interactions. Some parents criticised current cyber security education as insufficient to help children protect themselves from real-world risks. Teachers reported several constraints in existing cyber security education, including limited staff capability (especially among Personal, Social, Health and Economic (PSHE)\footnote{\url{https://pshe-association.org.uk/what-is-pshe-education}} education teachers), insufficient time and resources, and limited collaboration among stakeholders. Schools use various educational methods in classroom lessons and extra-curricular activities. Group and classroom discussions on scenarios relevant to children’s contexts are among the most effective methods. Teachers and parents also perceived game-based learning as effective, whereas it is not widely used in classrooms. They recommended designing educational games and other learning resources based on scenarios that reflect children's real-world contexts. Therefore, this work synthesises design considerations to support the development of scenario-based educational games that may help children better mitigate risks in real-world contexts.

\section{Related Work}

Studies addressing teachers' and parents' perspectives on cyber security education for children aged 11 to 14 years are limited. A study involving teachers, parents, and children aged 11--16 reported their attitudes toward online safety in relation to social networking and media creation (Web 2.0)~\cite{sharples2009safety}. The study highlighted common risks, such as online strangers and cyber bullying, and children's attitudes towards them. However, the study does not represent the current situation as it was published in 2009 and reported that only 11\% of teachers said they provide e-safety lessons, while 43\% never did. In addition, little is reported about the strengths and gaps of the cyber security education provided in schools. Similarly, Mishna et al.~\cite{mishna2020if} identified perspectives of teachers, parents, and children, but the scope of their study is limited to cyber bullying.

Other related studies explore the perspectives of either teachers or parents alone. A study that focused on identifying cyber security risks for children aged 11--13 in Canada, involving teachers, classified the risks as conduct, content, and contact~\cite{maqsood2021they}. However, it did not address the strengths and gaps in school-based cyber security education. A study involving Norwegian parents reported that they struggle to monitor activities, balance trust vs control, and lack the technical skills to protect their children online~\cite{quayyum2021understanding}. However, this study does not address parents' perspectives on cyber security education at school, which could help evaluate the impact of the education children received.

Previous studies have also highlighted constraints in schools' cyber security education. Primary and lower secondary educators in Scotland reported they received very little structural support or resources to deliver cyber security education~\cite{lamond2025teachers}. A systematic literature review on elementary cyber security education also reported critical gaps in curriculum coherence, teacher readiness, and overall stakeholder alignment~\cite{liu2025systematic}. Role clarity and collaboration among parents, teachers, and policymakers are also lacking~\cite {xu2025cybersecurity}. These studies mainly focus on primary schools, and the findings may not reflect the situation in secondary schools, where most children aged 11--14 attend. 

Understanding teachers' and parents' perspectives on the strengths and gaps in cyber security education for children helps evaluate its impact on children's daily online interactions. It will also help to identify constraints and propose possible solutions, including designing effective intervention approaches. This section shows that previous work has not sufficiently addressed teachers' and parents' perspectives on strengths and gaps of cyber security education for children aged 11--14. Little has been reported on how children apply their cyber security lessons in everyday online interactions, and on their views and design requirements for cyber security educational games. This paper addresses these gaps.

\section{Methods}

\subsection{Study Design}

The study uses semi-structured interviews with teachers and parents to gather in-depth insights into key areas of children's cyber security education. These interviews allow flexibility in the conversation, enabling participants to share their perspectives and experiences while ensuring key topics are covered consistently across all interviews. A pre-interview questionnaire enabled collecting demographic information and interview scheduling preferences.

The semi-structured interview questions were developed based on the study's four research questions. Interviews with teachers addressed three RQs (RQ1, RQ2 \& RQ4), while interviews with parents addressed all RQs. We identified interview questions to address each RQ, and included additional follow-up questions during the interview as needed. We used a pre-interview questionnaire to collect participants' demographics and interview scheduling preferences.


\subsection{Study Method}

We conducted semi-structured interviews with 31 participants, comprising 15 teachers and 16 parents. We began recruiting participants after receiving ethical approval from the University's Central Research Ethics Advisory Group (CREAG; reference number CREAG014-11-24). We recruited participants using two complementary approaches. We recruited the first group of participants through researchers' institutional and personal networks. This approach secured seven teachers and six parents. Because this number was insufficient to achieve the desired sample size, we conducted a second recruitment round using the Prolific online participant recruitment platform. We recruited an additional eight teachers and ten parents through this platform. Participants recruited via the Prolific platform received a £10 payment through the platform to compensate for their time, whereas participants recruited through the first approach participated voluntarily without financial compensation. 

Before the main study, we conducted four pilot interviews. Two of them were conducted with university staff members. One participant was a former staff member with experience working with schools on online safety projects. The second participant was a current staff member with a child in the target age group. The remaining two pilot interviews were conducted with a computer science teacher and a pair of parents (a father and mother). The parents participated in a joint interview. We excluded data from the first two participants and included data from the remaining two interviews. Feedback from these four pilot interviews significantly enhanced the interview schedule and recruitment approach.

In total, we conducted 29 semi-structured interviews with 31 participants (see their demographics in Table~\ref{tab:demographics}). Two interviews involved paired participants by preference. The first involved the two parents mentioned above, and the second involved two school staff members. We used two modalities to conduct the interviews: online and in person. We interviewed 29 participants online via Microsoft Teams, and two teachers in person at their school. Each interview session lasted about 60 minutes and was video-recorded and automatically transcribed using Microsoft Teams. We manually verified and made substantial corrections to the auto-transcribed outputs before proceeding to analysis.   

\begin{table}[!t]
\centering
\caption{Demographic Characteristics of Participants}
\label{tab:demographics}
\footnotesize
\setlength{\tabcolsep}{3pt}
\renewcommand{\arraystretch}{0.95}
\newcommand{\demorow}[2]{\multicolumn{4}{@{}>{\raggedright\arraybackslash}p{\columnwidth}@{}}%
  {\hangindent=0.8em\hangafter=1\textit{#1:} #2}\\}
\begin{tabularx}{\columnwidth}{@{}l>{\raggedright\arraybackslash}Xrr@{}}
\toprule
\textbf{Characteristic} & \textbf{Category} & \textbf{Teachers (T)} & \textbf{Parents (P)}\\
 & & ($n$=15) & ($n$=16)\\
\midrule
Gender      & Female & 8 (53.3) & 7 (43.8)\\
            & Male   & 7 (46.7) & 9 (56.3)\\
\addlinespace[2pt]
Age (years) & 25--34    & 2 (13.3) & 1 (6.3)\\
            & 35--44    & 5 (33.3) & 1 (6.3)\\
            & 45--54    & 7 (46.7) & 13 (81.3)\\
            & 55--64    & 0 (0.0)  & 1 (6.3)\\
            & 65 and above & 1 (6.7)  & 0 (0.0)\\
\addlinespace[2pt]
School type\textsuperscript{a} & Non-selective state & 8 (53.3) & 11 (61.1)\\
            & Selective state & 5 (33.3) & 5 (27.8)\\
            & Independent     & 1 (6.7)  & 2 (11.1)\\
            & Other           & 1 (6.7)  & 0 (0.0)\\
\addlinespace[2pt]
Year group\textsuperscript{b} & Year 6 & 3 (20.0)  & 3 (16.7)\\
            & Year 7 & 13 (86.7) & 8 (44.4)\\
            & Year 8 & 13 (86.7) & 4 (22.2)\\
            & Year 9 & 12 (80.0) & 3 (16.7)\\
\midrule
\multicolumn{4}{@{}l}{\textbf{Teachers only} ($n$=15)}\\
\demorow{Role}{Computer Science (CS) 6 (40.0); PSHE 3 (20.0); CS and PSHE 2 (13.3); Designated Safeguarding Lead or related 4 (26.7)}
\demorow{Years of experience}{1--3: 4 (26.7); 4--6: 3 (20.0); 7--10: 3 (20.0); 11--15: 3 (20.0); more than 20: 2 (13.3)}
\midrule
\multicolumn{4}{@{}l}{\textbf{Parents only} ($n$=16)}\\
\demorow{Ethnicity}{White 9 (56.3); African or Caribbean 4 (25.0); Asian or Asian British 2 (12.5); Mixed or multiple 1 (6.3)}
\demorow{Highest education}{A-Levels or advanced vocational 2 (12.5); Bachelor's degree 8 (50.0); Master's degree 4 (25.0); Doctorate 2 (12.5)}
\demorow{Employment}{Full-time 12 (75.0); Part-time 1 (6.3); Self-employed 3 (18.8)}
\demorow{Children per parent}{One 14 (87.5); Two 2 (12.5)}
\demorow{Gender of child ($n$=18)}{Female 12 (66.7); Male 6 (33.3)}
\bottomrule
\end{tabularx}

\vspace{2pt}
\begin{minipage}{\columnwidth}
\scriptsize
\textit{Note:} Values are $n$ (\%). Parent gender matched parental role (9 fathers, 7 mothers).
\textsuperscript{a}Teachers: school they work in; parents: their child's school ($n$=18 children).
\textsuperscript{b}Teachers: year groups taught or supported (multiple selections allowed, so percentages exceed 100); parents: child's current year group ($n$=18 children).
\end{minipage}
\end{table}

\subsection{Data Analysis Method}

We conducted the data analysis using the codebook thematic analysis method, specifically the template analysis approach~\cite{brooks2015utility}. Template analysis is usually used to analyse interview transcripts and open-ended responses to written questionnaires. The flexibility of template analysis to allow multiple interpretations of interview outcomes, depending on the researcher's position and the study's specific context, makes it suitable for this study. In addition, the method enables hierarchical coding with a relatively high degree of structure to address the four sub-research questions. We developed a coding template (codebook) based on five interview transcripts and applied it to code the remaining transcripts, revising and refining it as needed.

\section{Results}
\label{sec:results}

\subsection{Social media and gaming platforms as central risk environments}

Teachers (T) and parents (P) have reported various risks that concern them. These risks are categorised using the 4Cs Framework~\cite{livingstone20214cs}, which classifies online risks to children. A previous version of this framework was also used to classify similar risks in a related study that involved school teachers~\cite{maqsood2021they}. According to this framework, the risks are classified as content, contact, conduct, contract and cross-cutting risks. Contact risks are the primary risks emphasised by almost all participants because children's increasing exposure to social media and online gaming platforms often involves communicating with others. Communicating with strangers online is the most commonly highlighted risk. For example, one teacher reported a related incident involving one of his students: \textit{``There was one [incident] where a child had arranged to meet somebody that they'd met online, and the fear was that they weren't who they said they were a 13-year-old girl.''} (T11). Another main risk in this category is grooming. One of the teachers reported a related incident that happened in their school: \textit{``We've had a recent issue with one of my students in year 8. A young lady in year eight who had been influenced, shall we say, by a boy from another school, but who was in Year 12, so he was 17, sending inappropriate images and was in the belief this young man at 17 was going to be her boyfriend''} (T10).

Parents and teachers also highlighted that children are overwhelmed by social media and not able to realise its impact on them. One parent emphasised that social media is overwhelming children and affecting their resilience to online harms: \textit{``[Social media] is just quite overwhelming and the kids are overwhelmed. They don't have time to think twice before they click the next button, and how [do] we expect them to be resilient?''} (P1). Other parents also explained that social media is changing how children behave. One parent whose child started using social media highlighted the impact: \textit{``she uses apps like TikTok, which completely change her from being a completely intelligent young lady, to a challenging child becoming brainwashed}'' (P7). Social media is also reported as a source of inappropriate content for children. Parents expect social media platforms to filter such content, although they don't believe the companies are doing so: \textit{``These big brands like TikTok, they should monitor things more, and they don't. I don't think they do a very good job''} (P8).

Gaming platforms are also referred to as risk environments, and parents are concerned as children are usually using them. Malicious adults misuse them to target children through social engineering, exposing them to various forms of harm. One of the parents reported her concern: \textit{``Fortnite is one that concerns me because it happened once before where a friend of [my son] got another adult game player to have conversations with them''} (P9). Another highlighted risk related to gaming platforms is the use of chat features to share scam messages and age-inappropriate content. One teacher highlighted that parents lack adequate monitoring of children's interactions on gaming platforms, making these platforms sources of risk to children: \textit{``Even if a parent is monitoring what their child's doing on social media, they might not be monitoring what their child's doing when they're playing online games. And a lot of these conversations and cyber bullying and these things happen through the gaming platforms. So parents are just unaware of that''} (T12).

\subsection{Current education creates awareness, but not reliable situated action}

Schools prepare their own curriculum to teach different cyber security concepts based on the national curriculum in England. However, participants criticise the curriculum as vague and outdated. For example, one teacher said: \textit{``The national curriculum for PSHE and for IT is very vague. There isn't a lot of specifics on what you need to cover''} (S9). This vagueness indicates teachers do not get the guidance they need from the national curriculum. They also criticise the curriculum for being outdated and for missing current developments, such as AI-related risks, since it was prepared in 2013. These notable gaps lead some schools not to follow it. One computer science teacher reported they do not follow the national curriculum: \textit{``We don't really follow the national curriculum, but we come up with a curriculum that's, I suppose, similar, if only because it deals with topical issues''} (S1). These gaps in the national curriculum forced teachers to rely on different sources when preparing their curriculum, which may cause important concepts to be overlooked and require extra time and effort to search for other sources during preparation.

Teachers reported covering various concepts through classroom lessons and extra-curricular activities. The most commonly addressed concepts include online interaction and relationship safety (managing risks from online strangers, cyber bullying and safe usage of social media); privacy and personal data protection; deception and trust online (phishing and social engineering); authentication (passwords); technical security threats and controls (cryptography, biometrics, hacking, malware, and network security). This broader coverage helped children build awareness of different cyber security risks and protection mechanisms. 

Teachers confirmed that most children are receptive to the education provided and demonstrate the required awareness. However, this awareness often does not translate into the decisions and actions they take online as they access different platforms and interact with others. One of the teachers said: \textit{``[children] can parrot stranger danger back at us, and they'll say, `oh, you don't know who people are online when you're talking to them’ because they've been taught that. But then when it actually comes to the situation... they see them as being friends sometimes''} (T9). Although children know about online stranger danger, they do not recognise that it could happen to them or that the people they talk to online are strangers. These gaps are similarly reported in other contexts such as sharing personal information. Although teachers feel children are engaged and understand the lessons in the classroom, they do not always apply that knowledge outside school: \textit{``You find that in lessons they'll be like, `yeah, I understand', really confident with cyber security, but then they will tell me about an incident that has happened where they have shared personal information with people... if something happens, it all goes out in the window and they just forget everything that you've said in school''} (T14). Teachers highlighted this awareness-action gap as a critical problem that requires attention, as it makes their teaching less effective in real-world contexts. This gap is visible even when children understand that their online actions are crimes, not just insecure practices. One teacher said: \textit{``They know it's a crime to share an intimate image of themselves, but... they don't always link that when they're actually at home using their devices''} (T12). The main reason highlighted by teachers for this gap between awareness and action is a lack of critical thinking while they are online. One teacher described the situation she saw in her daily interactions with children: \textit{``[Thinking critically] is really lacking across every student I've ever taught. In every single element of my conversation with them, there's very much an element of ‘I saw it online, so it's true’ in the conversation''} (T10).

On the other hand, some parents see the cyber security education their children get at school as insufficient to protect them from real-world risks. One parent, whose daughter is more tech-savvy than her peers at school, strongly criticised the education and said his daughter is getting nothing new from the education: \textit{``It's the most low quality, generic, simplistic advice that's often five years out of date. Yeah, it's sort of the security advice that even my daughter sees as out of date and weird... They get the same cyber security lesson, which is just `don't share stuff, don't go online when you shouldn't, don't, don't, don't, don't.'{}''} (P11). Another parent also reflected similar concern: \textit{``I do not think there is enough in schools to actually prepare children for the amount of IT and Internet use that they're actually using''} (P7). Some teachers confirmed the gaps these parents highlighted, especially in the PSHE lessons they provide. One of the PSHE teachers said: \textit{``[The lessons] are not great, I'll be honest; it's a bit one-size-fits-all... It's very surface level. It's very sort of a don't send inappropriate pictures of yourself or read the source carefully. It's very surface level. We try to do everything, and I think realistically we don't do anything particularly well''} (T10). Another teacher also reported a similar gap in his lesson: \textit{``Generally it's the same stuff I've been teaching throughout my teaching. I've only been teaching about five years. So in that time, it's generally hasn't moved on that much''} (T15). These repetitive and insufficient lessons represent a notable gap in the current cyber security education in such schools. This drastically reduces children's engagement and lowers the effectiveness of the lessons. One teacher noted this impact, saying that children are not receptive to such lessons.: \textit{``They are just passive about it. At worst, they kind of get a bit annoyed. Like, `yeah, I know. I know not to save my password'{}''} (T15).

Parents demand cyber security education that considers the nuances and real problems children face, with concrete, realistic scenarios they can apply in daily life. Given their children's increasing online exposure, they recommend providing cyber security lessons frequently and regularly assessing their children. They also recommend helping children understand how to navigate the risks they may face and handle the incidents they encounter. For example, one of the parents (P11) who highly criticised the existing education suggested that rather than just simply telling children not to talk to anyone on the Internet who they don't know in real life, it is better to make the advice more realistic to what they are actually going to do and focus on the real threats that actually come from that, to help them understand the consequences of their actions. Similarly, another parent (P1) suggested lessons which help children take calculated risks or stay mindful of the environment while surfing the Internet. 

\subsection{Cyber security education is constrained by staff capability, time, resources, and collaboration}

Teachers reported that cyber security education is constrained by limited staff capability, time and resource shortages, and insufficient collaboration among stakeholders. Constraints vary across schools, and some teachers reported that these constraints significantly affected the delivery of effective cyber security education.

\textbf{Lack of staff capability and buy-in:} Teachers reported that lack of staff capability is among their main challenges. For example, one teacher said: \textit{``One of the real barriers that we face in delivering this kind of session is lack of staff skills and capacity''} (T11). PSHE teachers are usually teachers of other subjects with limited PSHE training, and they reported this gap more often than computer science teachers. Two of the PSHE teachers who participated in this study teach Geography and History. This lack of specialisation leads to insufficient delivery, as teachers lack capability in that area. One of these PSHE teachers said: \textit{``I just get given the lesson plan, given the slides, and I just deliver it as I've been given it because [PSHE] is not my speciality''} (T15). In addition, the discussion with one of the PSHE teachers whose main role is teaching Geography revealed such teachers consider teaching PSHE as an additional task: \textit{``It would be great to have some extra resources and actually where PSHE doesn't then feel like another thing I have to do on my list of things I have to do''} (T10). This teacher also reported negative student perceptions while she provided PSHE lessons, as a Geography teacher: \textit{``There is a certain barrier of, `hang on, you were teaching me about volcanoes 40 minutes ago, and now you're standing up and teaching me or trying to teach me about inappropriate content.' So I think sometimes there's a real barrier between `you're my Geography teacher; why are you talking to me about this?'{}''} (T10).

\textbf{Time and resource constraints:} Time constraints are among the most frequently mentioned challenges by PSHE teachers, compared with Computer Science teachers. Even teachers who are delivering both PSHE and Computer Science emphasised the shortage of time to deliver PSHE lessons. PSHE teachers reported that PSHE lessons are usually delivered in tutor time, and that time is not sufficient. They also reported that the budget and resources allocated for PSHE are not sufficient. For example, one teacher reported that she had to deliver the PSHE lesson because her school has no PSHE teachers due to budget constraints. One parent who served as a governor of his child's school also confirmed a similar budget shortage.

\textbf{Insufficient collaboration among stakeholders:} Cyber security education is structurally distributed within schools, and different units are responsible for educating and supporting children. These include computer science/computing teachers, PSHE teachers, mentors, designated safeguarding leads and online safety coordinators. Cyber security lessons are mainly covered in PSHE and computer science/computing lessons. However, cyber security education and support efforts are unevenly coordinated in the schools. Some of the schools lack collaboration between computing and PSHE teachers. For example, one computer science teacher, the school's computer science lead, reported that she does not know what topics are covered in PSHE because of a lack of collaboration. On the other hand, one PSHE teacher, who is also a PSHE lead, indicated that she is designing cyber security-related lessons of the PSHE curriculum in collaboration with the computing lead. \textit{``We have decided to liaise more about it to make sure that we're both teaching similar things, but that we're not just teaching the same thing''} (T9). 

Collaboration between schools and parents is also crucial to providing effective education and support for children. Schools expect parents to actively engage in their children's education, reinforce what is taught at school, and ensure children are acting safely online at home. On the other hand, parents want to know what their children have learned in school and require support to play their role effectively. Teachers explained that some parents actively engage with the school on these matters and better support their children. However, some parents are disengaged, and teachers struggle to get those parents on board: \textit{``We do struggle with our parents... I don't think they understand what their role can be and the impact it can have on them, the children. I just think they're just leaving it to them because it's easy for [parents]''} (T14). One teacher also reported that some parents lack a proper understanding of their responsibility in children's cyber security education and consider it a role of schools: \textit{``Some parents sort of wash their hands of this responsibility and say `it's the school's job to teach my child about online safety'{}''} (T4). 

On the other hand, most parents confirmed that schools work closely with them and provide guidance, although some others said schools do not provide sufficient support. One of the parents who had a strong disagreement with her child on parental controls she put on social media usage reported that she couldn't get the support she needed from the school: \textit{``I've sent emails, and I've never got a response, and a really important, really important emails. I have to physically go to the office and say, `I need to speak to whichever teacher it is'. So very, very frustrating for me''} (P13). Effectively supporting children at home and maintaining the right level of control requires parents to have adequate cyber security awareness and understanding of what their children are learning in school. Some parents lack this level of awareness and cannot play their role effectively, and teachers understand the need to train them. However, changing this to practical actions is not feasible for some teachers. For example, one of the teachers who highlighted this gap in parents expressed her lack of time and interest in training the parents: \textit{``We can't teach the parents to cover these topics at home other than sending a PSHE list home, I have not got the time nor, frankly, the inclination to teach parents''} (T10). Overall, the findings show a notable gap between schools and parents, the two critical stakeholders in shaping children's cyber security education.

\subsection{Game-based learning is perceived as effective but rarely used}

The educational methods used in classes and extra-curricular activities vary across schools. Group and classroom-level discussions are among the primary methods applied in all schools. Discussions which focus on scenarios relevant to children's context are found to be more effective. Real-world scenarios which show the extreme consequences of unsafe online practices are also influential, as children understand the seriousness of the risks and internalise the consequences. Some teachers highlighted that children prefer a variety of activities and they particularly enjoy practical activities. Other methods teachers use include gamified quizzes, showing videos of real-world cases, slide-based presentations, practical activities such as designing secure apps, and role-play activities.

Teachers and parents perceived game-based learning as effective. Their main justifications include the following: children are interested in gaming, it helps lessons sink in, it makes lessons relatable, and it helps teachers initiate discussion about a topic after children play the game. Participants also mentioned that game-based learning will help increase children's motivation and engagement. However, it is not widely used in classroom education, although some teachers reported using game-based quiz platforms, such as Kahoot! (\url{https://kahoot.com/}) and Blooket (\url{https://www.blooket.com/}), to run quizzes on cyber security topics. One main reason is that existing games do not fit well into classroom lessons. Some teachers and parents also have concerns about game-based learning. One of the teachers (T3) mentioned that educational focus may be overshadowed by the entertainment features of the games and it can be abused if it is not implemented in the right way. The teacher recommended appropriate planning to address this concern. Two parents (P11 \& P3) also explained that games can be overly simple for certain children and can increase children's screen time respectively. Despite these concerns, none of the teachers and parents completely oppose game-based learning, and they highlighted its importance if it is designed and used appropriately to accommodate children's context and teachers' and parents' requirements.

\subsection{Requirements for designing educational games}

Designing effective cyber security educational games requires considering children’s contexts and stakeholders' requirements. This involves addressing teachers' and parents' needs while determining educational and non-educational design elements. Table~\ref{tab:game-requirements} presents design requirements derived from teachers' and parents' perspectives. The first three categories consist of educational design elements while the other are non-educational. Participants strongly recommended using age-appropriate scenarios that reflect daily online interactions. This makes the lesson transferable to their real-world context and may help address the awareness-action gap. It will also help motivate children to play the game.

Participants highlighted the need to make the game engaging and challenging. Participants strongly suggested using age-appropriate scenarios and content to make the game engaging. One parent (P1) explained that children's attention spans have diminished significantly and, therefore, the game should keep them engaged with the content. Competitions and leaderboards are also suggested ways to make games engaging and challenging, especially in multiplayer games. However, participants perceived them differently. Some participants believe competitions will enhance engagement and suggest including a leaderboard, while others see them as a hindrance to an enjoyable learning experience. One teacher said: \textit{``In some schools, having a leaderboard will work really, really well. In other schools, if you put a leaderboard on there, it can have a completely opposite effect where some students perhaps just don't try because they know or they feel like they're not going to get to the top of the leaderboard''} (T1). Considering these advantages and drawbacks, it is recommended to make competitions optional and allow children to opt out if they don't want to compete.

Teachers strongly recommended including a feedback mechanism to help them assess the game's learning impact and support students based on evidence. For example, one of the teachers said: \textit{``If you are letting your pupils play the game, you're effectively handing control of that child's learning over to the game. So, you need to have, as a teacher, some sort of reassurance and evidence to say that the child has learned something or has improved in a particular aspect of it, so the game has to provide feedback to the teacher that this is happening''} (T4). Another teacher (T10) also recommended accessing students' game profiles to better support students if they have questions about what they see on their profile. However, the teacher mentioned above (T4) disagrees with this idea due to privacy concerns about accessing and tracking students' profiles, especially if they use the game on personal devices outside of school. Therefore, games should include feedback mechanisms that do not compromise children's privacy.

\begin{table}[!t]
\caption{Scenario-Based Game Design Requirements}
\label{tab:game-requirements}
\centering
\footnotesize
\setlength{\tabcolsep}{2.5pt}
\setlength{\aboverulesep}{1pt}
\setlength{\belowrulesep}{1pt}
\begin{tabularx}{\columnwidth}{@{}
  >{\raggedright\arraybackslash}p{0.48\columnwidth}
  >{\raggedright\arraybackslash}X@{}}
\toprule
\textbf{Design requirement} & \textbf{Remark} \\
\midrule
\multicolumn{2}{@{}l@{}}{\textbf{Cyber security concepts}} \\
Prioritise concepts related to safe online interactions and relationships, privacy and personal data protection, and online deception and trust. & Participants recommended covering online stranger danger, cyber bullying, grooming, fraud, scams, deepfakes, misinformation and disinformation. \\
\midrule
\multicolumn{2}{@{}l@{}}{\textbf{Scenarios and stories}} \\
Use age-appropriate and realistic scenarios & Scenarios with real-life examples (stories) are recommended\\
Use scenarios showing consequences of actions or mistakes. & Stranger danger scenarios are prioritised by participants. \\
\midrule
\multicolumn{2}{@{}l@{}}{\textbf{Content delivery}} \\
Match content delivery to children's attention spans. & Present content in small chunks, each followed by an interaction \\
Match content delivery to school lessons. & Use daily episodes that fit within each day's lesson. \\
Make the contents up to date. &  \\
Omit videos or make them optional. & Children may be less interested in watching videos during gameplay. \\
\midrule
\multicolumn{2}{@{}l@{}}{\textbf{Interactive gameplay and progression}} \\
Make gameplay engaging and challenging. & Use relevant scenarios and content to make the game engaging. \\
Give players an outcome to work towards. & Associate outcomes with rewards. \\
Consider including leaderboards but make competition optional. & Offer competitive and non-competitive settings in the same game environment. \\
Use socially collaborative gameplay &  \\
Use levels with clear goals, such as quests. & Use small, varied tasks that build towards a larger goal. \\
Reflect situations children encounter in real life. & Use characters close to the players' age and include familiar game setups. \\
Allow children to personalise the game. &  \\
Balance fun with education. & Balance educational seriousness with enjoyable interaction \\
\midrule
\multicolumn{2}{@{}l@{}}{\textbf{Scaffolding, feedback and rewards}} \\
Give players immediate, meaningful feedback. & Assess achievements accurately and present results positively. \\
Offer hints and guidance. & Hints may have a cost when used. \\
Reward players for completing tasks or levels. & Suggested rewards include points and collectables. \\
Give teachers feedback on students' progress. & Help teachers assess what students have learned and identify where they need support. \\
\midrule
\multicolumn{2}{@{}l@{}}{\textbf{Game types}} \\
Consider a quiz-style game. & Participants saw quizzes as a familiar way to teach cyber security. \\
Consider a creative sandbox-style game. & Participants cited Minecraft's popularity among children and suggested a similar style. \\
\midrule
\multicolumn{2}{@{}l@{}}{\textbf{Platform and accessibility}} \\
Consider accessibility while selecting game platforms. & Participants suggested desktop and laptop (web-based) in a school context and a phone in a home setup. \\
Support cross-platform access to improve accessibility &  \\
Make the user interface attractive and accessible &  \\
\bottomrule
\end{tabularx}
\end{table}

\section{Discussion}
\label{sec:discussion}

Teachers and parents identified a range of online risks to children, with contact risks, particularly grooming and contact from strangers, raised most frequently. Teachers cover different cyber security concepts to help children protect themselves from these risks, and children are mostly receptive to these lessons. However, both teachers and parents highlighted that they do not fully translate the lessons into action in their daily online interactions. Parents reported that current education is not sufficiently aligned with the sophisticated harms and deception mechanisms children face in daily online interactions, and some teachers acknowledged these concerns. Lessons were criticised for being generic, simplistic, and repetitive. Parents' feedback aligns with a previous study that also criticised the fact that many cyber safety efforts rely on panic-driven recommendations such as 'Think before you click' or 'Don't share personal information'~\cite{wurtele2016technology}. General awareness and repeated warnings appear insufficient to help children navigate the contextual and adaptive deceptions used by online strangers and groomers. Current education does not sufficiently enable children to cope with the increasingly dynamic deceptive techniques. This echoes findings from a scoping review on cyber grooming in children and adolescents, which reported that although awareness of cyber grooming is growing, important gaps remain in the effectiveness of intervention programs~\cite{kaya2026understanding}.

Cyber security education should help children make the right decisions in their daily online interactions. Schools should use effective cyber security educational methods that can help children practise contextualised decision-making rather than merely recall rules and warnings. They should adopt methods that simulate how children protect themselves from online harms and give them opportunities to practise making right decisions they can apply in real-world contexts. Scenario-based activities can help children practise these decisions beyond memorising recommended practices. Teachers acknowledged that game-based learning can integrate real-world scenarios that help students apply classroom lessons to their real lives. Educational games can present scenario-based activities by simulating the risks children encounter in daily online interactions and the decisions they should make.


Our findings show that games can help teachers deliver lessons more effectively. However, teachers do not widely use game-based learning beyond gamified quizzes to deliver cyber security education. The main reason is the difficulty of fitting existing games into their lesson plans. The games are not customisable in ways that fit teachers' classroom contexts and lesson plans. As a result, they tend to avoid them and select or prepare other teaching materials that are easier to implement, even if they believe games can address the lesson better. A previous study found that teachers rarely use computer and mobile games because their rigid and incompatible formats make them difficult to adapt for classroom teaching, even though they are the most widely available type of cyber security educational resource~\cite{mcleod2024comparing}. Although teachers design other learning materials themselves, they may struggle to design games as they lack time and the required capability. Teachers reported time constraints, and the study mentioned above also confirmed that teachers have time constraints in preparing such learning materials, so they prefer to use available free, low-tech, modular, and modifiable resources. Therefore, empowering teachers to design and develop games more quickly, without technical expertise, may help address this problem and better utilise game-based learning in classroom lessons.

Large Language Models (LLMs) can support video game design, development, and research, and previous studies reported positive results~\cite {sweetser2024large}. This suggests that LLMs may help teachers design and develop educational games more quickly, without requiring technical expertise. Design considerations which reflect the needs of stakeholders, including teachers, parents, and children, can be provided to LLMs to generate game designs and functional prototypes aligned with stakeholders' needs. LLMs can also be used by other stakeholders, such as parents interested in developing games. However, their feasibility and effectiveness require further evaluation, and we aim to address this in our follow-up studies.

\section{Conclusion}

This study identified teachers' and parents' perspectives on strengths and gaps in children’s cyber security education. Participants described an awareness–action gap among children, and parents raised concerns about the education their children receive. Teachers also reported constraints on capacity, time, resources, and  stakeholder collaboration. Drawing on these findings, the study derived candidate requirements for scenario-based games that will help children practice taking appropriate action in real-world situations. It also proposed LLM-supported game design and development to reduce teachers' preparation burden. The reported findings come from adult interviews and therefore may not represent children's perspectives and preferences. Follow-up studies will identify children’s perspectives and evaluate the feasibility and effectiveness of LLM-supported game design and development.


\bibliographystyle{IEEEtran}
\bibliography{main}

\end{document}